%% file: main.tex
\documentclass[11pt,letterpaper,parskip=half,abstract=true]{scrartcl}

\usepackage[margin=1in]{geometry}
\usepackage{graphicx}
\usepackage{booktabs}
\usepackage{array}
\usepackage{tabularx}
\usepackage{multicol}
\usepackage{float}
\usepackage{placeins}
\usepackage{needspace}
\usepackage{amsmath}
\usepackage{amssymb}
\usepackage{microtype}
\usepackage{xcolor}
\usepackage{listings}
\usepackage[normalem]{ulem}
\usepackage{enumitem}
\usepackage{tikz}
\usetikzlibrary{arrows.meta,positioning}
\setcapindent{0pt}
\definecolor{linkblue}{RGB}{0,65,210}
\usepackage[colorlinks=true,citecolor=linkblue,linkcolor=linkblue,urlcolor=linkblue]{hyperref}

\definecolor{codekeyword}{RGB}{31,67,137}
\definecolor{codestring}{RGB}{145,57,38}
\definecolor{codecomment}{RGB}{58,108,67}
\lstdefinestyle{glassvmpython}{
  language=Python,
  basicstyle=\small\ttfamily,
  keywordstyle=\color{codekeyword}\bfseries,
  stringstyle=\color{codestring},
  commentstyle=\color{codecomment}\itshape,
  showstringspaces=false,
  columns=fullflexible,
  keepspaces=true,
  breaklines=true,
  breakatwhitespace=true,
  abovecaptionskip=9pt,
  captionpos=b
}

\let\plainref\ref
\let\plaincite\cite
\renewcommand{\ref}[1]{\textcolor{linkblue}{\uline{\mbox{\plainref{#1}}}}}
\renewcommand{\cite}[1]{\textcolor{linkblue}{\uline{\mbox{\plaincite{#1}}}}}

\title{GlassVM: Negotiated and Bounded Experimental Evidence for Heterogeneous Virtual Machines}
\author{Simone Cirillo\\\texttt{simone.cirillo@spook.ee}}
\date{}

\begin{document}
\maketitle

\begin{abstract}
	\input{sections/00_abstract.tex}
\end{abstract}

\input{sections/01_introduction.tex}
\input{sections/02_related_work.tex}
\input{sections/03_design.tex}
\input{sections/04_implementation.tex}
\input{sections/05_evaluation.tex}
\input{sections/06_downstream_consumer.tex}
\input{sections/07_limitations.tex}
\input{sections/08_conclusion.tex}

\paragraph{Availability.} GlassVM and its machine bundles are available at
\url{https://github.com/lospooky/glassvm} and
\url{https://github.com/lospooky/glassvm-machines}, respectively, under the
BSD 3-Clause license. The evaluated revisions are tagged \texttt{v0.4.0}
and \texttt{v0.3.4}, respectively.
Versioned software archives are preserved on Zenodo: GlassVM 0.4.0
\href{https://doi.org/10.5281/zenodo.25104904}{(10.5281/zenodo.25104904)}
and machine bundles 0.3.4
\href{https://doi.org/10.5281/zenodo.25104907}{(10.5281/zenodo.25104907)}.
Experiment scripts, requests, fixture digests, documented sources, and
licenses are available on the \href{https://github.com/lospooky/glassvm/tree/glassvm_paper}{GlassVM}
and \href{https://github.com/lospooky/glassvm-machines/tree/glassvm_paper}{machine-bundle}
\texttt{glassvm\_paper} branches.

\bibliographystyle{unsrturl}
\bibliography{references}

\appendix
\input{sections/09_workloads_appendix.tex}

\end{document}

%% file: sections/00_abstract.tex
Experiments studying executable programs require evidence of behavior under
specified machine, configuration, and input conditions. Across many runs,
retaining every event or frame can be costly, while missing evidence is
ambiguous without an account of what was requested and delivered. GlassVM does
not standardize the machines; it standardizes how experiments ask questions of
them. It provides a machine-independent evidence interface with pluggable bundles that
retain machine-specific semantics. Callers negotiate observations before
execution, consume selected evidence incrementally, and inspect fulfillment
afterward. We evaluate GlassVM on CHIP-8, PICO-8, and TIC-80 implementations.
Across 90 programs, selected events and frame fingerprints produced 0.221~GiB
of logical evidence, compared with 27.57~GiB for all normalized events and
full frames. Over a 1,000-fold increase in run length, online reduction used
about 5--6~MiB peak process memory, while retaining emissions reached the
1~GiB memory ceiling on each machine. Across 165 fault and conformance checks,
GlassVM distinguished unavailable and incomplete evidence, machine faults,
and delivery and recording failures; externally terminated runs remained
unpublished. Python and Rust consumers agreed on the
compared evidence in 90 shared-execution trials. A shared input-response
protocol distinguished reference programs from delayed and stuck controls on
all three machines. GlassVM enables experiments to reuse observation and
consumer interfaces across machines while accounting for evidence fulfillment.

%% file: sections/01_introduction.tex
\section{Introduction}
\label{sec:introduction}

Experiments on executable programs ask what a program does, how its behavior
changes under different conditions, and how it compares with other
programs. Evolutionary program search evaluates populations of candidate
programs~\cite{koza1992}, fuzzing explores behavior under generated
inputs~\cite{manes2021}, and comparative behavioral studies measure differences
among programs~\cite{galvan2020}. These activities motivate campaigns whose
observations feed further computation.
Here, executable behavior is the object of study, and the machine's semantics, configuration, and inputs define the
conditions under which it is observed.
Supporting such campaigns across machines calls for three capabilities:
selective evidence production and retention, accounting for observation
fulfillment, and a reusable interface across different machine semantics.

Observations can include execution events, input responses, and changes in
machine state or visual output. Producing and retaining all of this
evidence across many runs can overwhelm processing and storage budgets. For
instance, as our evaluation will show in Section~\ref{sec:observation-cost}, full frames can produce nearly three orders of
magnitude more evidence than frame fingerprints on one machine.
To make such campaigns practical, an experimental platform must give callers
control over which evidence is produced, reduced, and
retained~\cite{dtrace2004,hindsight2023}.

That selection creates another need: accounting for what was observed and what was not.
Consider an experiment that asks how often an input was applied but finds no
corresponding records. The behavior may not have occurred; its observation
may not have been requested, may have been unavailable, or may have gone
unfulfilled. Without accounting for the observation, an absence can look like
a fact. Automated analyses need the observation's scope and fulfillment
alongside its records to interpret that absence.
Related work on runtime verification and provenance distinguishes conclusions
from partial executions and records their context~\cite{bauer2011rv,noworkflow2015}.

Experiments across machines need a reusable observation interface that respects
differences between their execution models. Studies of computational life
illustrate related behavioral questions across programming languages and
instruction sets~\cite{arcas2024}. A CHIP-8 instruction, a fantasy-console
callback, and a video frame represent different units of execution, and machines
differ in their inputs and observable state. Shared
questions need a contract for what each machine can supply and what each
execution provides, without treating those units as interchangeable.

To address these needs, we introduce GlassVM as a framework for studying executable behavior across
heterogeneous machines through selective observation and fulfillment accounting.
It consists of a machine-independent core, pluggable machine bundles,
and caller-owned consumers. A bundle supplies an emulator implementation and
its execution and evidence semantics; the shared contracts connect it to the
experimental caller. Before execution, the caller's evidence request is
negotiated against the bundle's declarations. Afterward, a receipt accounts
for fulfillment. Execution, evidence fulfillment, delivery, recording, and publication report separate outcomes.
Consumers can reduce selected evidence incrementally or
retain it for inspection. This prospective negotiation and retrospective
accounting make observation an explicit part of the experiment.

GlassVM does not standardize the machines; it standardizes how experiments
ask questions of them.

We evaluate GlassVM using independently implemented CHIP-8, PICO-8, and TIC-80
runtimes. Across 90 programs, selected events and frame fingerprints produced
0.221~GiB of logical evidence, compared with 27.57~GiB for all normalized
events and full frames. As run length increased from 600 to 600,000 frames,
the online reducer remained near 5--6~MiB peak process memory; retaining
emissions reached the 1~GiB memory ceiling on all three machines. Fault and
conformance checks exercised the reporting of unavailable and incomplete
evidence, machine faults, delivery failures, and persistence failures. Python
and Rust consumers agreed on the compared evidence in 90 shared-execution
trials. We also built two small downstream consumers: Glass
Garden summarizes selected evidence, while Glass Relay applies a shared
input-response protocol across the three machines.

% Review contributions after all other sections are finalized
The paper makes three contributions:
\begin{itemize}[leftmargin=*]
	\item A negotiated evidence contract that records availability before
	      execution and accounts for fulfillment afterward, with separate outcome
	      domains and bundle-owned execution and evidence semantics.
	\item A modular implementation across three machines, with measurements of
	      evidence volume, memory, recording, and Rust/Python delivery costs.
	\item Two demonstrative consumers that use the same evidence interface across machines:
	      one summarizes execution, and the other tests a shared input-response
	      protocol.
\end{itemize}

%% file: sections/02_related_work.tex
\section{Related Work}

\paragraph{Executable behavior as an experimental subject.}
In genetic programming, Galv{\'a}n and Stapleton measure behavioral differences
between programs by comparing their outputs on specified
inputs~\cite{galvan2020}. Tierra~\cite{ray1991tierra} and
Avida~\cite{ofria2004avida} study evolving programs in purpose-built virtual
machines with integrated analysis. Digital-evolution experiments likewise study the behaviors of executable
organisms~\cite{fortuna2017}. Ag{\"u}era y Arcas et al.
investigate the emergence of self-replicating programs across several
computational substrates~\cite{arcas2024}. In an early fuzzing study,
Miller et al. repeatedly ran Unix utilities with randomly generated inputs to
investigate crashes and hangs~\cite{miller1990fuzz}. Novelty search has been applied to evolving
programs~\cite{lehman2010}; more broadly, MAP-Elites uses behavioral
descriptors to organize diverse high-performing solutions~\cite{mouret2015}.
These approaches motivate repeated execution and behavioral measurement.

\paragraph{Experimental interfaces.}
The Arcade Learning Environment (ALE) standardizes agent interaction with
Atari games, exposing actions, observations, and emulator
state~\cite{ale2013}. Gym Retro builds environments on libretro emulators and
uses game-specific data to interpret state and define tasks; its Sonic
benchmark studies generalization across levels~\cite{gymretro2018}. The
Behaviour Suite organizes comparisons around defined environments,
interaction, and analysis~\cite{bsuite2020}. These interfaces make interaction
reusable, including interpretations of game state.

\paragraph{Selective observation and online analysis.}
Tracer drivers let independent analyzers select event attributes at the
source~\cite{tracer2007}; DTrace combines selective probes and predicates with
online aggregation and recording-error reporting~\cite{dtrace2004}. BISM and
BeepBeep separate instrumentation from event processing, allowing multiple
analyses to use the same execution~\cite{bism2023}. Caliper's annotations,
measurement services, and runtime
collection policies let independently developed producers and consumers share
context, with measurements processed online or recorded~\cite{caliper2016}.
Selection and consumer separation are therefore established tools for making
observation reusable and controlling its cost.

\paragraph{Partial observations and provenance.}
Selection also determines what remains available for later analysis. Dapper
uses sampling to control tracing cost~\cite{dapper2010}, while Hindsight
retains trace data temporarily and retrieves selected traces after a detectable
symptom~\cite{hindsight2023}. Runtime verification addresses a different
question: Bauer et al. use an inconclusive verdict when a partial observation
does not yet determine a property's truth~\cite{bauer2011rv}. Provenance work
distinguishes prospective provenance, what a computation is specified to
do, from retrospective provenance, what an execution did. noWorkflow captures
both for scripts, along with the deployment environment~\cite{noworkflow2015}.

\paragraph{Heterogeneous execution and analysis.}
MetaEmu synthesizes simulators from architecture descriptions and supplies
observers across devices~\cite{metaemu2022}; Icicle reuses instrumentation
across instruction sets through a common intermediate
representation~\cite{icicle2023}. Avatar\textsuperscript{2} orchestrates
different targets and transfers state between tools~\cite{avatar2018}.
Columbo's modular-simulation design translates simulator-specific logs into
type-specific event streams, applies configured causal rules to construct
spans, and can process input online without persisting the input
logs~\cite{columbo2024}. Each approach makes analysis reusable across a
particular boundary: a shared representation, a target interface, or a
configured translation of observations.

\paragraph{Replay and retrospective analysis.}
PANDA supports repeatable whole-system analysis through record and
replay~\cite{panda2015}; PyPANDA exposes Python callbacks for live or
replayed execution~\cite{pypanda2021}. ReVirt and rr likewise record execution
material for later inspection~\cite{revirt2002,rr2017}. Replay allows analyses
to be chosen after the initial execution without requiring every analysis
event to have been materialized in advance. Its retained replay material
serves a different purpose from evidence selected for a particular question
before execution.

\par\medskip
Studies of executable behavior motivate questions about programs across
executions, from purpose-built evolutionary environments to heterogeneous
machines. Existing systems provide ways to select, process, retain, and replay
evidence. Agent interfaces standardize interaction, and selective
tracers control event production. GlassVM builds on these ideas at the
experiment's evidence boundary: the caller requests evidence from a machine,
and preparation resolves those requirements against bundle declarations. Following the
prospective/retrospective distinction, a prepared observation records the
request and negotiated capability availability, while a receipt accounts for
fulfillment. At the contract's reported granularity, these records distinguish
evidence that was not requested, an unavailable optional capability, and an
incomplete or failed channel. Rather than requiring one shared execution
representation, machine bundles retain responsibility for the meaning of
their native evidence and declared normalized observations. The shared
contract lets consumers ask questions across those independently implemented
machines.

%% file: sections/03_design.tex
\section{Design}

GlassVM organizes experiments around explicit contracts between a
machine-independent core, machine bundles, and callers with their own
consumers. Four design choices make the resulting tradeoffs explicit:

\paragraph{Keep semantics with the machine.}
Bundles define how their machines execute and what their evidence means.
This requires each bundle to supply its own semantics and translations, in
exchange for a shared interface that does not impose one machine's model on
the others.

\paragraph{Choose evidence before execution.}
Callers select and negotiate evidence before a run, limiting production to what
the experiment requests. Selection is what makes campaigns over many programs
feasible; its cost is that callers must decide in advance what to collect.

\paragraph{Account for fulfillment.}
Preparation records the negotiated observation and a receipt reports its
fulfillment. This adds accounting to each run and requires callers to inspect
it, so that missing evidence need not be interpreted from records alone.

\paragraph{Separate outcomes.}
Execution, evidence fulfillment, delivery, recording, and publication are reported as
distinct outcomes. Callers handle more results, gaining a view of which part
of the run succeeded or failed.

The following subsections describe the modular architecture, the observation
contract, the execution lifecycle, and evidence consumption in that order.

\subsection{Modular Architecture and Machine Bundles}

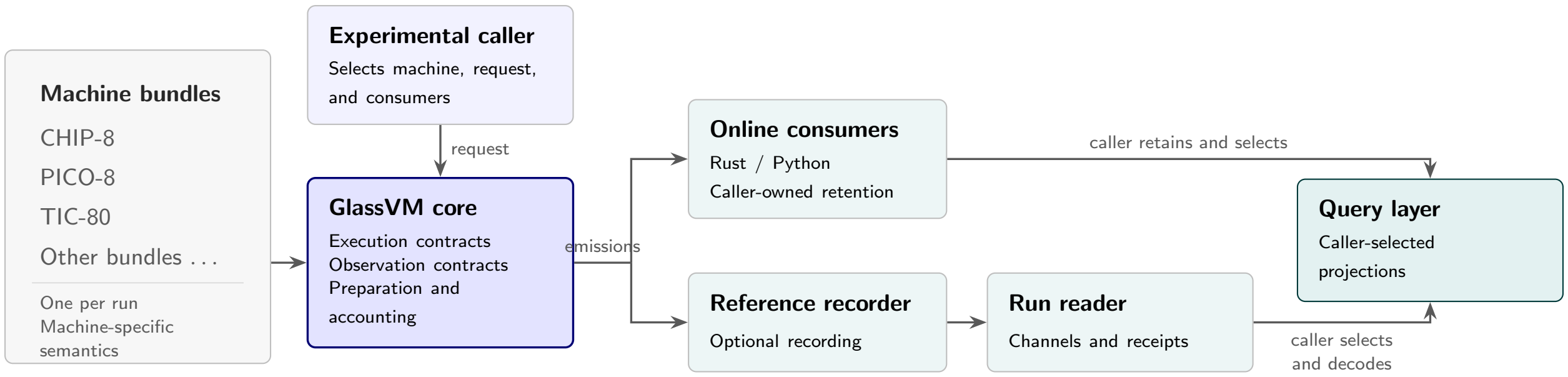
\begin{figure}[H]
	\centering
	\input{figures/architecture.tex}
	\caption{GlassVM's modular architecture. A caller selects a bundle and
		evidence consumers through shared contracts. The three named bundles are
		examples of an extensible set. Selected emissions can be consumed online
		or recorded; the caller can supply retained or decoded evidence to the
		query layer.}
	\label{fig:architecture}
\end{figure}

Figure~\ref{fig:architecture} shows the ownership boundaries. The
machine-independent \emph{core} defines contracts for execution requests, preparation,
observation, evidence delivery, and accounting. An experimental \emph{caller} selects
a machine and supplies an artifact, configuration, input schedule, execution
controls, and evidence requirements. The caller also chooses \emph{consumers} and
whether to retain their output.

A machine \emph{bundle} connects to the core through those contracts. It supplies a
machine descriptor, artifact and input declarations, an emulator backend and
session, evidence declarations, and normalizers for its capabilities. A
\emph{capability} is a named, requestable result that a bundle derives from
execution evidence or machine state, such as a visual summary. The bundle
passes its declarations to shared machinery that validates execution
requests and negotiates observation requirements. During execution, the core
invokes the bundle's session through the shared interfaces; the session
implements the machine's behavior. An independently implemented machine joins
the system by providing a bundle for these interfaces.

The bundle owns the meaning of its observations, much as Gym Retro uses
game-specific data to interpret state~\cite{gymretro2018}. Native evidence
retains its machine-specific representation and semantics; bundle-owned
translation can expose normalized observations where compatible meanings are
declared.
Consumers attach through the shared emission interface and decide how to use
the selected evidence.

\subsection{Negotiated Observation Contract}

Before a run starts, GlassVM validates the execution request and negotiates
the evidence the caller wants to collect. These produce two separate results:
a prepared execution context, \texttt{PreparedRun}, and a negotiated
observation contract, \texttt{PreparedObservation}.

The caller requests evidence and capabilities; the bundle declares what it
supports and what each capability requires. Preparation resolves those
prerequisites, including dependencies between capabilities. If a required
prerequisite is unavailable, preparation fails. If an optional capability's
prerequisite is unavailable, that capability is reported as unavailable and
the rest of the request can proceed.

The observation contract records what was requested and negotiated before
execution. It groups evidence into channels by kind, such as normalized
events, native evidence, and frames. Afterward, an
\texttt{EvidenceReceipt} reports which requested channels were fulfilled,
along with capability outcomes, budget use, and evidence failures. This follows the prospective and retrospective distinction in
provenance research~\cite{noworkflow2015}. At the reported granularity, the
contract and receipt distinguish evidence that was not requested, unavailable
capabilities, and incomplete fulfillment. They do not by themselves establish
whether an individual unobserved behavior occurred.

Callers can request several kinds of evidence. Normalized events describe
shared facts where bundle schemas give them compatible meanings; native
evidence carries facts defined by the bundle. For example, the normalized
\texttt{FrameCompleted} event records a frame boundary, while the CHIP-8 native
\texttt{chip8.execution\_summary} reports machine-specific counts. Other
channels provide artifacts such as a \texttt{FrameArtifact}, which contains a
frame or its fingerprint, as well as snapshots of machine state and selected
input values.

Bundle normalizers compute capability outputs incrementally from selected emissions, using
bounded state; Caliper similarly supports online processing of
measurements~\cite{caliper2016}. When finalizing, a normalizer may also inspect
negotiated final machine state. For example, CHIP-8's visual trajectory
capability counts changes and repetitions between successive frame
fingerprints. Capability outputs have their own receipts.

Evidence budgets limit selected emissions, while separate recorder limits bound
its buffers.

\subsection{Execution and Failure Semantics}
\label{sec:execution-failure}

\begin{figure}[!t]
	\centering
	\resizebox{0.78\linewidth}{!}{\input{figures/lifecycle.tex}}
	\caption{Execution and observation lifecycle. Preparation separates
		admitted execution from negotiated evidence. Selected emissions reach
		consumers during the run; distinct outcomes account for execution, evidence,
		delivery, recording, and optional publication.}
	\label{fig:lifecycle}
\end{figure}
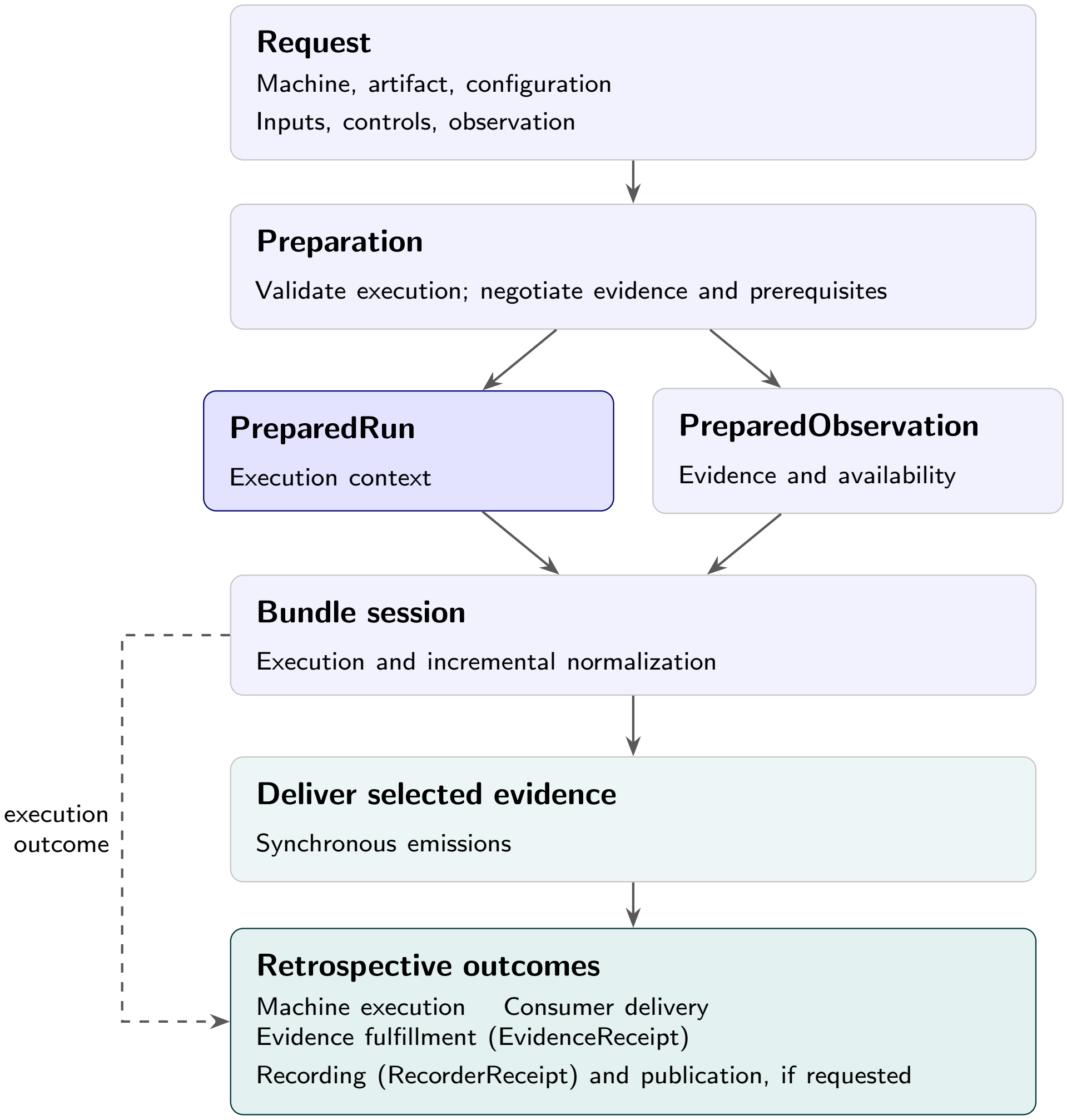

Figure~\ref{fig:lifecycle} follows a request through the run. Preparation
validates the artifact, configuration, input catalog and schedule, and execution
controls against the selected bundle. Configuration is fixed for the session.
An input schedule may be empty; when inputs are scheduled, they are applied in
deterministic order under the machine's coordinate policies. The prepared \emph{execution identity} describes admitted
execution material, including the machine, artifact, configuration, schedule,
controls, and live-input interface. The \emph{observation identity} describes the
negotiated evidence contract. Matching execution identities therefore need not
imply matching observation requests.

A bundle session executes using the prepared execution and observation contexts.
Selected emissions are delivered synchronously to attached consumers and, if
requested, the reference recorder. A slow consumer can apply backpressure:
for example, execution waits while a consumer processes an emitted event.
The recorder preserves order within each evidence channel, but does not record
a single order across channels.

After recording is finalized, \emph{publication} makes the completed recording
available for later inspection. Execution, evidence fulfillment, consumer
delivery, recorder finalization, and publication have distinct outcomes. For
example, a consumer delivery failure
is reported as an evidence-delivery failure rather than a machine fault; an
interruption can also prevent recorder finalization. Conversely, a recorder
can publish a complete physical record whose evidence receipt marks fulfillment
as incomplete. Publication requires a finalized recorder receipt and the atomic
publication step; evidence completeness remains relative to the negotiated
request.

\subsection{Evidence Consumption and Inspection}

Caller-owned Rust and Python consumers receive selected evidence incrementally
during execution. They can aggregate, further filter, or summarize it without
retaining a complete run; callers may also discard emissions or retain a chosen
projection. Glass Garden and Glass Relay, described in Section~\ref{sec:downstream}, illustrate
downstream uses of the shared interface.

The optional reference recorder retains selected evidence for later inspection.
Its finalization and \texttt{RecorderReceipt} account for persistence separately
from the \texttt{EvidenceReceipt}'s fulfillment accounting. Recording and
publication have their own outcomes, as described in Section~\ref{sec:execution-failure}. Retention
remains a caller choice: bounded framework paths do not bound what a consumer
keeps or the total data a recorder writes.

A published run reader opens a recording for later inspection, giving callers
access to its recorded channels and its evidence and recorder receipts. A
caller can select and decode records from those channels and pass the resulting
events to the query layer. The query layer analyzes the supplied events in
memory; it does not read recorder storage itself, so its analyses can also use
evidence from other sources. These include filtering and control-flow and
state-access projections. If events were filtered out or their coverage is
unknown, the control-flow projection does not assume that two consecutively
observed instructions executed immediately one after the other.
For capability results, a caller can construct a separate view from selected
outputs and an \texttt{EvidenceReceipt}. The view keeps the results alongside
their fulfillment statuses, so an analysis can inspect both the values and
whether the requested capabilities were fulfilled, unavailable, or incomplete.

%% file: figures/architecture.tex
\makebox[\linewidth][c]{\resizebox{\linewidth}{!}{%
\begin{tikzpicture}[
  >=Stealth,
  card/.style={draw=black!25, rounded corners=3pt, line width=0.5pt,
    align=left, inner sep=8pt, font=\sffamily\fontsize{9}{11}\selectfont},
  flow/.style={->, draw=black!65, line width=0.8pt},
  note/.style={font=\sffamily\fontsize{7.5}{9}\selectfont, text=black!65, align=left},
  heading/.style={font=\sffamily\bfseries\fontsize{9}{11}\selectfont, text=black!85}
]
  % One bundle supplies machine-specific execution and evidence semantics.
  \node[card, fill=black!3, text width=3.0cm, minimum height=4.2cm]
    (bundles) at (0,0) {};
  \node[heading, anchor=west] at (-1.45,1.52) {Machine bundles};
  \node[note, anchor=west, font=\sffamily\fontsize{9}{11}\selectfont] at (-1.45,0.93) {CHIP-8};
  \node[note, anchor=west, font=\sffamily\fontsize{9}{11}\selectfont] at (-1.45,0.40) {PICO-8};
  \node[note, anchor=west, font=\sffamily\fontsize{9}{11}\selectfont] at (-1.45,-0.13) {TIC-80};
  \node[note, anchor=west, font=\sffamily\fontsize{9}{11}\selectfont] at (-1.45,-0.66) {Other bundles $\ldots$};
  \draw[black!15] (-1.42,-1.02) -- (1.42,-1.02);
  \node[note, anchor=west] at (-1.45,-1.60) {One per run\\Machine-specific\\semantics};

  \node[card, fill=blue!5, text width=3.0cm] (caller) at (4.06,1.9)
    {\textbf{Experimental caller}\\[3pt]{\fontsize{7.5}{9}\selectfont Selects machine, request,\\and consumers}};
  \node[card, fill=blue!11, draw=blue!45!black, line width=0.8pt,
    text width=3.0cm] (core) at (4.06,-0.75)
    {\textbf{GlassVM core}\\[3pt]{\fontsize{7.5}{9}\selectfont Execution contracts\\Observation contracts\\Preparation and\\accounting}};

  \node[card, fill=teal!7, text width=2.9cm] (online) at (9.12,0.64)
    {\textbf{Online consumers}\\[3pt]{\fontsize{7.5}{9}\selectfont Rust / Python\\Caller-owned retention}};
  \node[card, fill=teal!7, text width=2.9cm] (recorder) at (9.12,-1.55)
    {\textbf{Reference recorder}\\[3pt]{\fontsize{7.5}{9}\selectfont Optional recording}};
  \node[card, fill=teal!7, text width=3.0cm] (reader) at (13.18,-1.55)
    {\textbf{Run reader}\\[3pt]{\fontsize{7.5}{9}\selectfont Channels and receipts}};
  \node[card, fill=teal!11, draw=teal!45!black, text width=3.0cm]
    (query) at (17.34,-0.45)
    {\textbf{Query layer}\\[3pt]{\fontsize{7.5}{9}\selectfont Caller-selected\\projections}};

  \draw[flow] ([yshift=-0.75cm]bundles.east) -- (core.west);
  \draw[flow] (caller.south) -- node[note, right] {request} (core.north);
  % A single emission stream branches into the two optional consumption paths.
  \coordinate (branch) at (6.62,-0.75);
  \draw[draw=black!65, line width=0.8pt] (core.east) -- node[note, above] {emissions} (branch);
  \draw[flow] (branch) |- (online.west);
  \draw[flow] (branch) |- (recorder.west);
  \draw[flow] (recorder.east) -- (reader.west);
  \draw[flow] (online.east) -- node[note, above] {caller retains and selects} (17.34,0.64) -- (query.north);
  \draw[flow] (reader.east) -- node[note, below, align=center] {caller selects\\and decodes} (17.34,-1.55) -- (query.south);
\end{tikzpicture}%
}}

%% file: figures/lifecycle.tex
\resizebox{0.72\linewidth}{!}{%
	\begin{tikzpicture}[
			>=Stealth,
			box/.style={draw=black!22, rounded corners=4pt, fill=blue!5, align=left,
					text width=4cm, minimum height=0.8cm, inner sep=8pt, font=\sffamily\small},
			flow/.style={->, line width=0.75pt, draw=black!65}
		]
		\node[box, text width=8.4cm] (request) at (0,0)
		{\textbf{Request}\\[3pt]{\scriptsize Machine, artifact, configuration\\Inputs, controls, observation}};
		\node[box, text width=8.4cm] (prep) at (0,-2.05)
		{\textbf{Preparation}\\[3pt]{\scriptsize Validate execution; negotiate evidence and prerequisites}};
		\node[box, fill=blue!11, draw=blue!45!black] (run) at (-2.5,-4.1) {\textbf{PreparedRun}\\[3pt]{\scriptsize Execution context}};
		\node[box] (obs) at (2.5,-4.1)
		{\textbf{PreparedObservation}\\[3pt]{\scriptsize Evidence and availability}};
		\node[box, text width=8.4cm] (session) at (0,-6.15)
		{\textbf{Bundle session}\\[3pt]{\scriptsize Execution and incremental normalization}};
		\node[box, fill=teal!7, text width=8.4cm] (delivery) at (0,-8.2)
		{\textbf{Deliver selected evidence}\\[3pt]{\scriptsize Synchronous emissions}};
		\node[box, fill=teal!11, draw=teal!45!black, text width=8.4cm] (outcomes) at (0,-10.45)
		{\textbf{Retrospective outcomes}\\[3pt]{\scriptsize Machine execution \quad Consumer delivery\\Evidence fulfillment (EvidenceReceipt)\\Recording (RecorderReceipt) and publication, if requested}};
		\draw[flow] (request) -- (prep);
		\draw[flow] (prep) -- (run);
		\draw[flow] (prep) -- (obs);
		\draw[flow] (run) -- (session);
		\draw[flow] (obs) -- (session);
		\draw[flow] (session) -- (delivery);
		\draw[->, dashed, line width=0.75pt, draw=black!65] (session.west) -- ++(-1.2,0)
		-- node[midway, left, align=right, font=\sffamily\scriptsize] {execution\\outcome}
		++(0,-4.3) -- (outcomes.west);
		\draw[flow] (delivery) -- (outcomes);
	\end{tikzpicture}%
}

%% file: sections/04_implementation.tex
\section{Implementation}

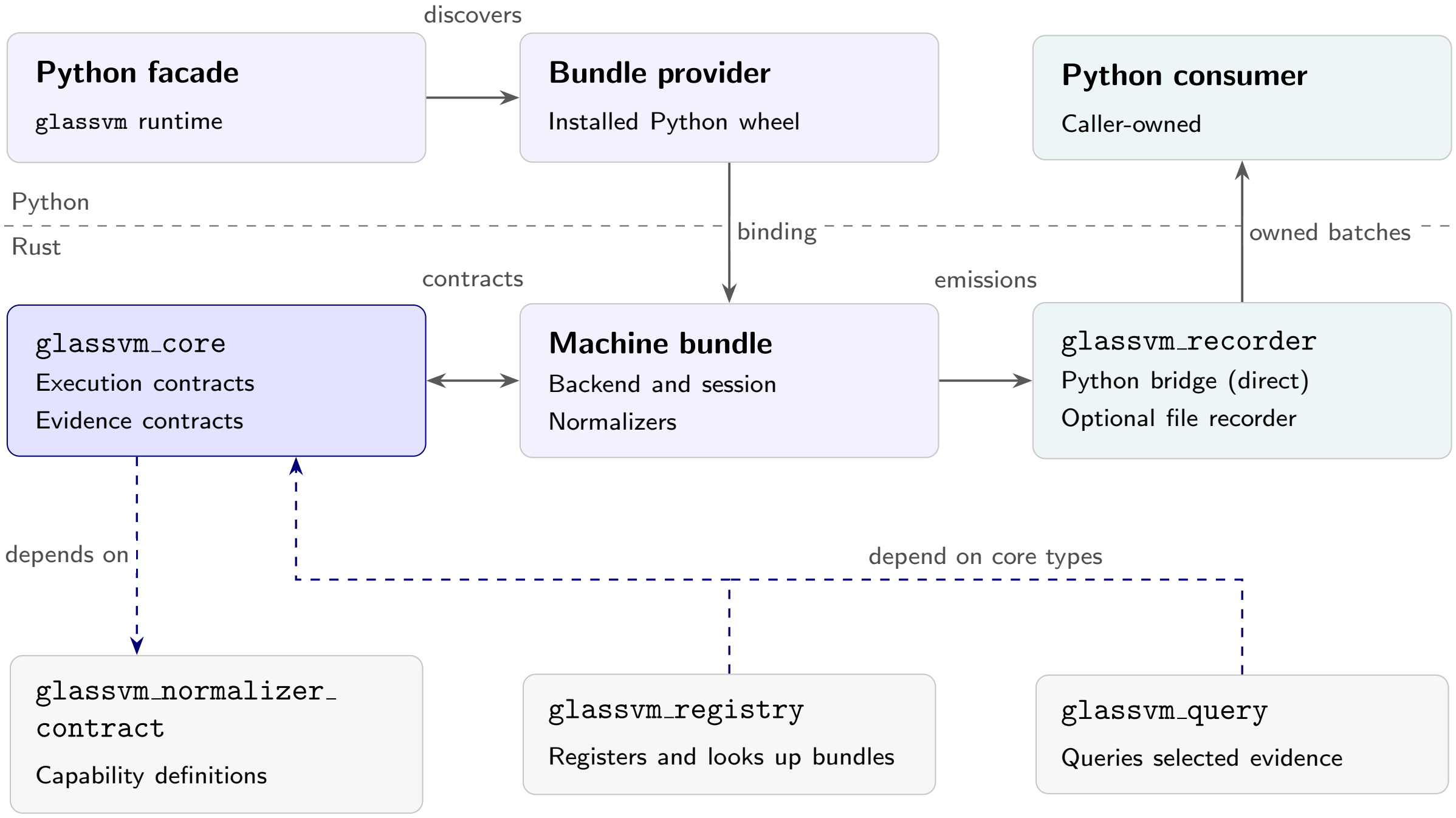
\begin{figure}[!htbp]
	\centering
	\input{figures/implementation.tex}
	\caption{Physical implementation across the Python/Rust boundary. The
		installed provider binds the facade to a machine bundle. The recorder crate
		contains a direct Python bridge and an independently optional file recorder;
		the bridge does not read recorded files. Dashed blue arrows show crate
		dependencies; solid arrows show runtime relationships.}
	\label{fig:implementation}
\end{figure}

\paragraph{Runtime assembly.}
GlassVM's execution machinery and shared contracts are implemented in
Rust. The generic Python facade discovers installed providers through entry points,
resolves the requested machine ID, and delegates preparation to that provider.
Its binding constructs the bundle's Rust session, which executes through the
shared contracts; the facade contains no hard-coded machine implementations.
Figure~\ref{fig:implementation} shows the physical components and language
boundary. The PyO3~\cite{pyo3guide} bridge lives in the recorder crate, but sends emissions
directly to Python consumers; file recording is optional.

Listing~\ref{lst:experiment} discovers a CHIP-8 provider, prepares a program
requesting frame-completion events and frame hashes, and runs it with the
reference recorder as an evidence consumer. It then inspects execution and
evidence-fulfillment status, publication status, and the published-run reference.
The remaining request fields specify contract metadata and settings.

\begin{lstlisting}[style=glassvmpython, float=!t,
  caption={A minimal CHIP-8 experiment with negotiated observation and durable evidence.},
  label={lst:experiment}]
import glassvm

observation = dict(
    schema_version=dict(major=2, minor=1, patch=0), guarantee="summary",
    normalized_events=dict(events={"kinds": ["frame_completed"]},
                           access_detail="none", state_diffs=False),
    frames={"capture": "hashes"}, capabilities=[],
    native_evidence=dict(enabled=False, all=False, kinds=[]),
    snapshots={"capture": "none"}, input_value_evidence={"enabled": False},
    budgets={}, overflow="fail",
)
runtime = glassvm.Runtime.discover()
prepared = runtime.prepare(
    "chip8", bytes.fromhex("600170011202"),  # Set V0; increment; loop.
    observation=observation,
    execution_controls={"frame_limit": 60, "step_limit": None,
                        "bundle_limits": []},
)
result = prepared.execute(
    file_recorder=glassvm.FileRecorder("example-run")
)
print(result["machine_execution"]["status"])
print(result["evidence_fulfillment"]["status"])
print(result["publication"]["status"])
print(result["published_run"])
\end{lstlisting}
\paragraph{Machine bundles.}
We chose to implement CHIP-8, PICO-8, and TIC-80 because they combine
contrasting machine semantics with a practical scope for independent
implementation. CHIP-8~\cite{rca1978chip8} provides a compact, instruction-driven baseline with
configurable behavior and explicit key input. PICO-8~\cite{pico8manual} and TIC-80~\cite{tic80documentation} instead execute
cartridges through callback-based frames; their independently implemented Lua 5.4~\cite{luareference}
runtimes have distinct artifact and input conventions. Our bundles implement
documented compatibility subsets of these fantasy consoles rather than complete
replicas. Bundle conformance and
machine tests cover artifact admission and execution.
Each machine also has publicly available programs and community
resources~\cite{chip8archive,pico8bbs,tic80community}. Together, 
these characteristics make the three machines useful experimental testbeds: 
their existing program ecosystems offer potential subjects of study, 
while their distinct execution, input, artifact, and observation semantics
exercise the shared contract without requiring machine-specific behavior in the core. 
Table~\ref{tab:machines} summarizes their interfaces and fidelity boundaries. 

\begin{table}[H]
	\centering
	\small
	\input{generated/heterogeneity_table.tex}
	\caption{Machine interfaces and fidelity boundaries at the evaluated source
		revision. Frame and step coordinates retain bundle-specific meanings.}
	\label{tab:machines}
\end{table}

\paragraph{Identities.}
Each preparation yields two identities, one for what will run and one for
what will be observed. The execution identity is computed from a canonical
CBOR~\cite{rfc8949} encoding of the machine, artifact, configuration, resolved inputs,
live-input interface, and controls; the artifact itself is identified by
its SHA-256 digest. The observation identity is a domain-separated SHA-256
fingerprint of the negotiated observation, encoded as JSON using GlassVM's canonical representation.

\paragraph{Evidence delivery and persistence.}
Evidence reaches consumers synchronously as it is produced. Rust sinks
borrow each emission; for Python consumers, a PyO3 bridge converts
emissions to owned values and delivers them in bounded batches, by default
32 items or 256~KiB of logical data, with any larger record delivered on its
own. Python delivery reports its own outcome, independent of recording.

The optional reference recorder makes selected evidence durable. It writes
channel records incrementally as CBOR-encoded segments with bounded
buffering, stages metadata and receipts in a temporary directory, finalizes
its receipt, and publishes the run with an atomic directory rename. A run
reader then exposes the recorded channels and receipts.

The Rust \texttt{glassvm\_query} crate operates on finite projections supplied
by the caller. Its event query engine holds an in-memory vector of normalized
events and supports filtering and control-flow and state-access projections.
The caller may select and decode recorded events through the run reader or
supply events from another source; the query crate does not open recorder files.
A separate capability view accepts outputs and an evidence receipt.

% Connect to evaluation table with bytes
\paragraph{Evidence volume.}
GlassVM distinguishes emission-side logical evidence volume, recorder-side logical volume, and encoded block-payload volume.
Before recording, logical evidence bytes count the canonical JSON size of each emitted payload,
except snapshots, which are counted by their raw byte length. The recorder
also reports a logical count that includes its record wrappers. Its encoded-byte
count measures the stored block payloads, excluding segment framing and metadata;
it is therefore smaller in scope than the total published directory size.

%% file: figures/implementation.tex
\resizebox{0.96\linewidth}{!}{%
	\begin{tikzpicture}[
			>=Stealth,
			box/.style={draw=black!22, rounded corners=4pt, fill=blue!5, align=left,
					text width=4.1cm, minimum height=1.05cm, inner sep=9pt, font=\sffamily\small},
			support/.style={draw=black!22, rounded corners=4pt, fill=black!3, align=left,
					text width=4.1cm, minimum height=0.75cm, inner sep=8pt, font=\sffamily\small},
			arrow/.style={->, line width=0.75pt, draw=black!65},
			label/.style={font=\sffamily\scriptsize, text=black!70, fill=white, inner sep=2pt}
		]
		\node[box] (facade) at (-5.8,0)
		{\textbf{Python facade}\\[3pt]{\scriptsize \texttt{glassvm} runtime}};
		\node[box] (provider) at (0,0)
		{\textbf{Bundle provider}\\[3pt]{\scriptsize Installed Python wheel}};
		\node[box, fill=teal!7] (consumer) at (5.8,0)
		{\textbf{Python consumer}\\[3pt]{\scriptsize Caller-owned}};

		\draw[dashed, draw=black!60] (-8.2,-1.45) -- (8.2,-1.45);
		\node[label, anchor=south west] at (-8.2,-1.40) {Python};
		\node[label, anchor=north west] at (-8.2,-1.50) {Rust};

		\node[box, fill=blue!11, draw=blue!45!black] (core) at (-5.8,-3.2)
		{\textbf{\texttt{glassvm\_core}}\\[3pt]{\scriptsize Execution contracts\\Evidence contracts}};
		\node[box] (bundle) at (0,-3.2)
		{\textbf{Machine bundle}\\[3pt]{\scriptsize Backend and session\\Normalizers}};
		\node[box, fill=teal!7] (recorder) at (5.8,-3.2)
		{\textbf{\texttt{glassvm\_recorder}}\\[3pt]{\scriptsize Python bridge (direct)\\Optional file recorder}};

		\draw[arrow] (facade) -- (provider);
		\node[label] at (-2.9,0.95) {discovers};
		\draw[arrow] (provider) -- node[label,right] {binding} (bundle);
		\draw[<->, line width=0.75pt, draw=black!65] (core) -- (bundle);
		\node[label] at (-2.9,-2.05) {contracts};
		\draw[arrow] (bundle) -- (recorder);
		\node[label] at (2.9,-2.05) {emissions};
		\draw[arrow] (recorder) -- node[label,right] {owned batches} (consumer);

		\node[support] (normalizer) at (-5.8,-7.2)
			{\texttt{glassvm\_normalizer\_}\\\texttt{contract}\\[3pt]{\scriptsize Capability definitions}};
		\node[support] (registry) at (0,-7.2)
			{\texttt{glassvm\_registry}\\[3pt]{\scriptsize Registers and looks up bundles}};
		\node[support] (query) at (5.8,-7.2)
			{\texttt{glassvm\_query}\\[3pt]{\scriptsize Queries selected evidence}};
		\draw[->, dashed, draw=blue!45!black, line width=0.65pt]
			([xshift=-0.9cm]core.south) -- node[label, left] {depends on} ([xshift=-0.9cm]normalizer.north);
		\draw[->, dashed, draw=blue!45!black, line width=0.65pt]
			(registry.north) -- (0,-5.45) -| ([xshift=0.9cm]core.south);
		\draw[dashed, draw=blue!45!black, line width=0.65pt]
			(query.north) -- (5.8,-5.45) -- (0,-5.45);
		\node[label] at (2.9,-5.20) {depend on core types};
	\end{tikzpicture}%
}

%% file: generated/heterogeneity_table.tex
% Generated by generate_heterogeneity.py; edit heterogeneity.json instead.
\begin{tabularx}{\linewidth}{l >{\raggedright\arraybackslash\hsize=.85\hsize}X >{\raggedright\arraybackslash\hsize=1.15\hsize}X}
\toprule
\textbf{Machine} & \textbf{Artifact and execution} & \textbf{Inputs and evidence} \\
\midrule
CHIP-8 & Raw bytecode loaded at 0x200; instruction steps, configurable quirks and instructions per frame. & Individual keys at frame start, scheduled or live; normalized and native evidence, frame artifacts and derived capabilities. \\
\addlinespace[6pt]
PICO-8 & Text, PNG or raw cartridges; bounded Lua 5.4 compatibility runtime with callback-based frames and a documented headless API subset. & Individual scheduled buttons at frame start; bundle-specific native and frame schemas, normalized events and derived capabilities. \\
\addlinespace[6pt]
TIC-80 & Binary .tic cartridges; bounded Lua 5.4 compatibility runtime with TIC callback-based frames and a documented API subset. & Scheduled gamepad state at frame start; bundle-specific native and frame schemas, normalized events and derived capabilities. \\
\bottomrule
\end{tabularx}

%% file: sections/05_evaluation.tex
\section{Evaluation}
\label{sec:evaluation}

We evaluate the three requirements established in the \hyperref[sec:introduction]{Introduction}. Sections~\ref{sec:observation-cost} and~\ref{sec:memory} examine control over evidence production, retention, and resource costs. Section~\ref{sec:accounting-evaluation} evaluates accounting for requested and unfulfilled observations and failures. Section~\ref{sec:equivalence} examines reuse of the observation interface across machines with distinct semantics.

\paragraph{Setup.}
\label{sec:setup}
The evaluation used GlassVM 0.4.0 and machine provider wheels 0.3.4,
built from Git-tagged revisions \texttt{b7a95c2019e8} and
\texttt{c10b5359a28f}, respectively. The Rust memory and timing trials
built the machine examples from the recorded machine checkout with the
published GlassVM 0.4.0 crates. Trials used independent processes on an
x86-64 WSL2 host with CPython 3.12.13 and Rust 1.97.1. Timing trials ran
serially without warmups. We report descriptive statistics for the tested
workloads and configurations~\cite{kalibera2013}. Trial counts below refer
to independent executions.

Three program cohorts recur in the evaluation.
Cohort A, the reference set, contains one fixed program per machine and is
used for request-type, run-length, and sink-cost comparisons. Cohort B
contains three programs per machine and is used for event-selection/frame-
representation and Python-filtering comparisons. Cohort C contains 30
programs per machine and is used to measure evidence-volume scaling.
Programs in all cohorts were selected from the machine's publicly available corpora when their licenses permitted use in this study, they ran on the corresponding GlassVM bundle, and they required no interactive input.
Appendix~\ref{app:programs}, \emph{Evaluation Programs}, documents each
cohort's membership, sources, and digests.

\subsection{Selective Observation and Evidence Volume}
\label{sec:observation-cost}

An \emph{observation request} is the caller's choice of what evidence to
collect from an execution. To measure how that choice affects evidence
volume, we compared the nine request types in Table~\ref{tab:observation-requests}.
We ran each type on \hyperref[app:cohort-a]{Cohort A} at a 600-frame limit
and with no scheduled input.
\begin{table}[htbp]
  \centering\small
  \renewcommand{\arraystretch}{1.2}
  \begin{tabularx}{\linewidth}{lX}
    \toprule
    Request type & Evidence selected \\
    \midrule
    Disabled & No evidence channels. \\
    Lifecycle & Normalized run lifecycle events. \\
    Selected events & A small set of normalized event kinds, chosen per machine. \\
    All events & All available normalized event kinds. \\
    Native summary & The machine's native execution summary. \\
    Frame fingerprints & A fingerprint for each completed frame. \\
    Full frames & The full artifact for each completed frame. \\
    Visual summary & A derived visual capability and its event and frame-fingerprint prerequisites. \\
    Mixed & The visual-summary selection plus the native execution summary. \\
    \bottomrule
  \end{tabularx}
  \caption{Observation request types compared on the reference program for each machine.}
  \label{tab:observation-requests}
\end{table}
\FloatBarrier

For the \emph{selected events} request type, we chose a subset of normalized
event kinds for each machine. All three subsets included frame completion.
The CHIP-8 subset also included display writes and input samples; the PICO-8
subset included input application and graphics activity; and the TIC-80
subset included input application, input samples, graphics activity, and
trace events.

Each request type ran five times per machine, for 135 executions. All of them completed,
fulfilled their requested evidence, finalized and published their reference recording.
Repetitions agreed on evidence item counts and logical byte totals. Each
frame-only request emitted 600 frame artifacts per run. In those runs, full frames
occupied about 71, 70, and 922 times the logical volume of their respective fingerprints for
CHIP-8, PICO-8, and TIC-80, respectively.

\begin{figure}[H]
  \centering
  \includegraphics[width=0.96\linewidth]{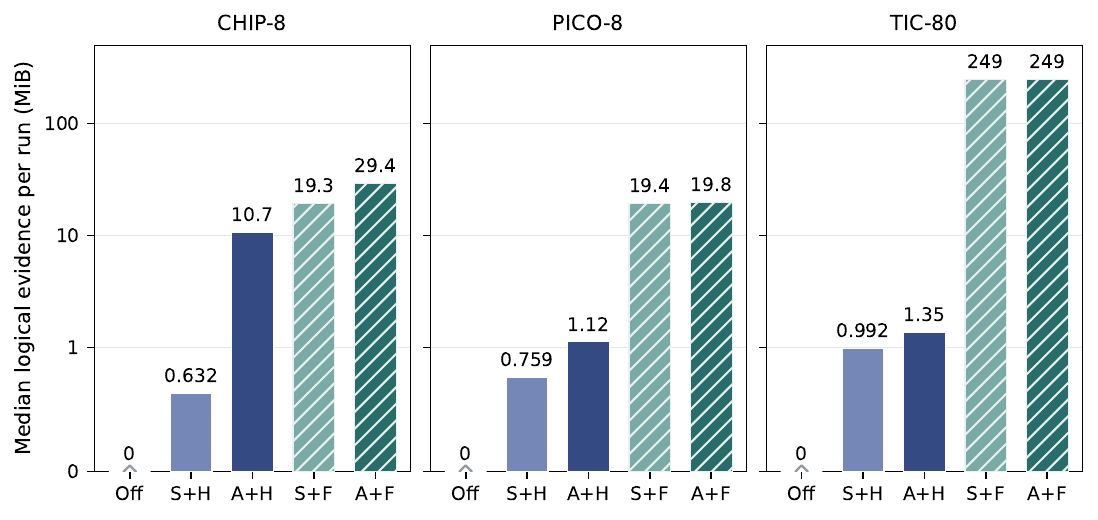}
  \caption{Median logical evidence per run for Cohort B (nine trials per
    machine and request type). Off disables observation; S/A select a subset
    or all normalized event kinds; H/F request frame fingerprints or full
    frames. Blue bars show fingerprints and hatched teal bars show full frames;
    lighter shades select events and darker shades select all events. The vertical
    axis is symmetric-log.}
  \label{fig:observation-policy-volume}
\end{figure}

Because Cohort A uses one reference program per machine, those results show
request effects only for those programs. We therefore isolated event
selection and frame representation on \hyperref[app:cohort-b]{Cohort B},
which contains three programs per machine, to see how these choices affect
per-run evidence volume across different programs.
Five request types ran three times each: disabled observation, plus
four combinations of event scope and frame representation. Selected events
and all events are denoted S and A; frame hashes and full frames are H and F.
The combinations are S+H, A+H, S+F, and A+F, for 135 executions total.
Comparing S+H with A+H, median logical evidence per run rose from 0.63 to
10.66~MiB on CHIP-8, from 0.76 to 1.12~MiB on PICO-8, and from 0.99 to
1.35~MiB on TIC-80. Comparing S+F with A+F, it rose from 19.32 to 29.36~MiB
on CHIP-8, from 19.44 to 19.80~MiB on PICO-8, and from 248.56 to 249.20~MiB
on TIC-80. Full-frame evidence dominated the latter two comparisons, while
event selection made a larger difference on CHIP-8. Figure~\ref{fig:observation-policy-volume}
shows the median volume for all five request types.

We also tested whether source-side event selection reduces the data a
downstream consumer processes without changing its result. For each Cohort B
program, paired runs requested frame fingerprints and computed the same
event summary. In one run, GlassVM selected the summary's event kinds before
delivery; in the paired run, all normalized events reached a Python consumer,
which applied the same filter downstream. The summaries and machine results
matched in all 27 pairs. Source-side selection reduced median logical bytes
delivered to the Python consumer from 11.25 to 0.69~MiB on CHIP-8, 1.20 to
0.83~MiB on PICO-8, and 1.60 to 1.20~MiB on TIC-80.

\hypertarget{cohort-c-volume}{}Per-run volumes do not show how evidence accumulates when a campaign covers
many programs. We therefore measured cumulative evidence volume for the compact S+H and full-evidence A+F requests across \hyperref[app:cohort-c]{Cohort C},
comprised of 30 programs per machine. Each run was limited to 600 frames, and
each program ran three times under each request using the reference recorder.
That gives 540 executions: 3 machines × 30 programs per machine × 3 repetitions × 2 request types. All completed with fulfilled evidence and published recordings.

Across Cohort C, the 270 executions for each request type produced cumulative
totals of 0.221~GiB of logical evidence for S+H and 27.57~GiB for A+F. Thus,
A+F produced 124.6 times as much logical evidence. Table~\ref{tab:selection}
breaks these totals down by machine.

Across those same executions, encoded recorder blocks totalled 0.176~GiB
for S+H and 15.11~GiB for A+F. The corresponding published run directories
occupied 0.232 and 15.18~GiB in aggregate, including metadata and file
overhead. The volume gap reflects two changes in A+F: it includes all
normalized event kinds and stores full frame artifacts instead of fingerprints.

\begin{table}[H]
  \centering\small
  \renewcommand{\arraystretch}{1.2}
  \begin{tabular}{lrrr}
    \toprule
    Machine & S+H & A+F & A+F / S+H \\
    \midrule
    CHIP-8 & 0.067 & 2.53 & \(37.5\times\) \\
    PICO-8 & 0.067 & 1.80 & \(27.0\times\) \\
    TIC-80 & 0.087 & 23.24 & \(266.5\times\) \\
    \midrule
    Total  & 0.221 & 27.57 & \(124.6\times\) \\
    \bottomrule
  \end{tabular}
  \caption{Cumulative logical evidence in GiB across Cohort C. S+H pairs
    selected events with fingerprints; A+F pairs all events with full frames.
    Each request type contributes 90 trials per machine. Ratios use unrounded
    totals; logical evidence counts payload bytes before recorder encoding.}
  \label{tab:selection}
\end{table}

\Needspace{10\baselineskip}
\subsection{Incremental Processing and Lifecycle Cost}
\label{sec:memory}

To measure how evidence-handling choices affect memory and storage as
executions grow longer, we compared three setups on Cohort A at 600, 6,000, 60,000, and 600,000 frames.
\emph{Retain} kept every emission in memory. \emph{Reduce} processed evidence
online: a bounded visual-summary reducer counted selected event and frame
statistics, including changes and repeats between successive frame
fingerprints, while a null sink discarded emissions instead of retaining
them. \emph{Record} persisted selected evidence with the reference recorder.

For each machine and run length, all three setups used the same configuration,
empty input schedule, and request for normalized events, frame hashes, and
the visual summary. Peak RSS was measured using Linux \texttt{VmHWM}. Each
execution was capped at 1~GiB RSS and 600 seconds; recorder executions also
had a 1~GiB temporary-storage cap.

Across a 1,000-fold increase in run length, Reduce stayed between 5.24 and
5.64~MiB in median peak RSS across machines and lengths. Retain reached
median peaks of 580~MiB for CHIP-8, 381~MiB for PICO-8, and 565~MiB for
TIC-80 at 60,000 frames. At 600,000 frames, the single Retain execution for
each machine reached the 1~GiB RSS ceiling.

\begin{figure}[H]
  \centering
  \includegraphics[width=0.93\linewidth]{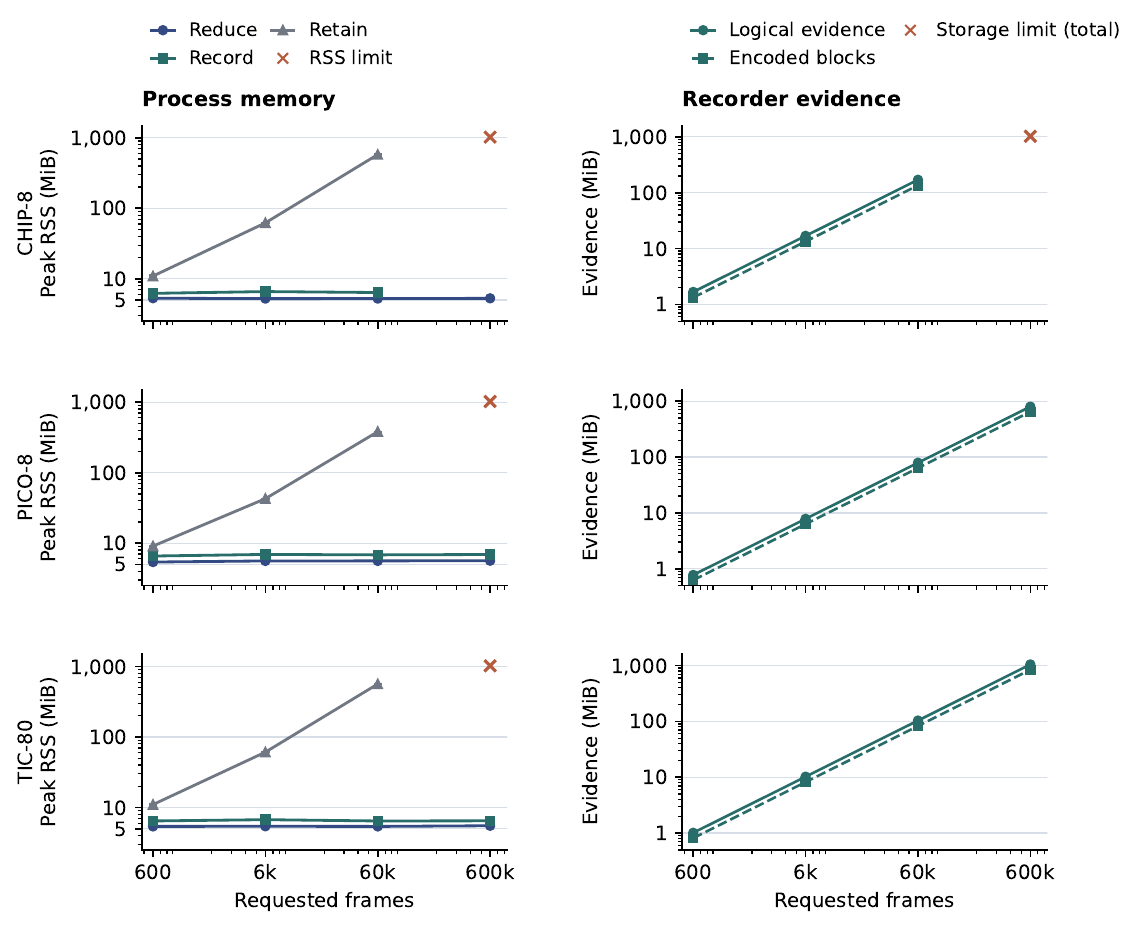}
  \caption{Process memory and recorder evidence across run lengths, with one
    row per machine. Memory bars span observed minima and maxima. Points
    through 60,000 frames summarize three trials. Crosses mark the 1~GiB RSS
    limit reached by each machine's single Retain trial at 600,000 frames, and
    the 1~GiB total temporary-storage limit reached by all three CHIP-8 Record
    trials at that length.}
  \label{fig:memory-recorder-volume}
\end{figure}

At 600,000 frames, the three Record executions for PICO-8 and TIC-80 had
median peak RSS of 6.90 and 6.47~MiB, respectively. The three CHIP-8 Record
executions had sampled peak RSS around 6.3~MiB. As
Figure~\ref{fig:memory-recorder-volume} (left) shows, memory grew under
Retain but remained low under Reduce and Record.

The PICO-8 and TIC-80 Record executions completed, writing 647 and 840~MiB
of encoded recorder data, respectively. All three CHIP-8 Record executions
reached the storage ceiling. Figure~\ref{fig:memory-recorder-volume} (right)
shows how logical evidence and encoded recorder data grew with run length.

To examine memory use with Python providers and bounded framework buffering
across more programs and observation choices, we repeated the 540 Cohort C
configurations from the cumulative evidence-volume comparison in
Section~\ref{sec:observation-cost} in Python worker processes. This pass reproduced the same per-run logical-
evidence, encoded-recorder, and published-directory totals. Median peak RSS
ranged from 30.9 to 31.1~MiB for S+H and from 31.9 to 36.6~MiB for A+F.
These measurements include the Python interpreter and provider bindings; the
lower RSS figures above come from Rust executables.

\Needspace{5\baselineskip}
To measure the time cost of producing and delivering evidence, we ran
two dedicated timing comparisons on Cohort A at 60,000 frames. Lifecycle time includes
machine execution and evidence handling; for Record it also includes
recorder finalization and publication.

The Rust comparison isolates the cost of observation and recording. It compares
disabled observation with Reduce and Record, using three executions per
machine for each setup. Table~\ref{tab:rust-timing} shows the additional
time associated with observation and recording for each machine.

\begin{table}[htbp]
  \centering\small
  \renewcommand{\arraystretch}{1.2}
  \begin{tabular}{lrr}
    \toprule
    Machine & Reduce vs. disabled & Record vs. Reduce \\
    \midrule
    CHIP-8 & +6.32 & +10.24 \\
    PICO-8 & +2.61 & +5.23 \\
    TIC-80 & +8.60 & +7.52 \\
    \bottomrule
  \end{tabular}
  \caption{Differences between median Rust lifecycle times, in seconds, at
    60,000 frames. Each setup ran three times per machine. Record includes
    finalization and publication.}
  \label{tab:rust-timing}
\end{table}

\FloatBarrier
The second comparison focuses on the cost of delivering evidence to Python consumers and the recorder.
To do so, we ran five modes ten times per machine
(150 executions): observation disabled, the visual request with no external
sink, a Python consumer, the reference Rust recorder, and both of them together.
The observed runs used the same program, configuration, frame limit, and
visual request. The no-external-sink mode is analogous to Reduce.

Table~\ref{tab:delivery-cost} reports the disabled and observed baseline
times, then compares each delivery mode with the observed baseline using
differences paired by machine and repetition.

\begin{table}[htbp]
  \centering\small
  \renewcommand{\arraystretch}{1.2}
  \begin{tabular}{lrrrrr}
    \toprule
    & \multicolumn{2}{c}{Absolute (s)} & \multicolumn{3}{c}{$\Delta$ vs. no sink (s)} \\
    \cmidrule(lr){2-3}\cmidrule(lr){4-6}
    Machine & Disabled & No sink & Python & Recorder & Both \\
    \midrule
    CHIP-8 & 0.08 & 6.53 & +1.74 & +10.24 & +12.40 \\
    PICO-8 & 13.72 & 16.01 & +0.98 & +5.49 & +6.18 \\
    TIC-80 & 4.02 & 12.58 & +1.29 & +7.25 & +8.87 \\
    \bottomrule
  \end{tabular}
  \caption{Python lifecycle times at 60,000 frames. Each mode ran ten times per
    machine. Absolute values are medians; differences are medians paired by
    repetition. Recorder times include finalization and publication.}
  \label{tab:delivery-cost}
\end{table}

On CHIP-8, the visual request enables per-instruction step recording, whereas
the disabled request uses frame-at-a-time execution. The measured median
lifecycle time rose from 0.08 seconds without observation to 6.53 seconds with
the visual request and no external sink; CHIP-8 also showed the largest effect
of event selection on evidence volume in Section~\ref{sec:observation-cost}.

\subsection{Fulfillment and Failure Accounting}
\label{sec:accounting-evaluation}

Missing evidence can have different explanations: it may have been unavailable,
undelivered, or successfully delivered with no matching observations. Machine
and recording failures introduce further outcomes to account for. We tested how
GlassVM reports these cases across 165 fault and conformance checks spanning
preparation, execution, delivery, and publication, shown in Table~\ref{tab:fault-cases}.

Synthetic catalogs derived from
each bundle's input declarations also exercised shared and transitive
prerequisites.

\begin{table}[H]
\centering\small
\renewcommand{\arraystretch}{1.2}
\begin{tabularx}{\linewidth}{l r X}
\toprule
Condition & Cases & Observed contractual outcome \\
\midrule
Unsupported required / supported request & 30 & Unsupported capability, event, or native kind rejected in preparation; supported control accepted. \\
Optional capability / dependency closure & 18 & Unavailable optional capability reported; synthetic shared and transitive dependencies resolved. \\
Python callback / sink rejection & 36 & Delivery failure reported for callback exceptions or rejected emissions. \\
Budget exhaustion & 18 & Nine runs interrupted on failure; nine allowed incomplete evidence and published recordings. \\
Recorder create / write / finalize & 27 & Recorder failure reported; publication prevented. \\
Publication collision & 9 & Finalized recording remained unpublished. \\
Guest fault & 9 & Machine fault reported independently of evidence fulfillment. \\
External termination & 9 & Staging remained; no publication or returned outcome. \\
Zero-frame request & 9 & Frame channel complete with zero items. \\
\bottomrule
\end{tabularx}
\caption{Controlled preparation, delivery, execution, and persistence checks. Case counts include repetitions; the dependency-closure and sink-rejection checks use synthetic test contexts.}
\label{tab:fault-cases}
\end{table}

\begin{samepage}
We also checked how receipts describe missing evidence. In nine runs that
allowed incomplete evidence after budget exhaustion, finalized recordings were
published and every evidence receipt reported incomplete fulfillment. In a
separate zero-frame case, a run ended before emitting a frame, and its receipt
reported fulfilled delivery of zero frame items. The receipt distinguishes a
fulfilled request that produced no frame items from a frame channel that was
not requested.
\end{samepage}

\subsection{Cross-Machine Contract Reuse and Evidence Consistency}
\label{sec:equivalence}

The shared contract gives experiments the same way to request evidence and
inspect execution results across bundles, while each bundle supplies its own
evidence semantics. We exercised that interface on all three machines and
checked consistency within each machine.

We first examined whether changing the observation request changed the
reported execution outcome. For each machine, we used its Cohort A reference
program and the same configuration across nine request types. Each request ran
three times for 600 frames, giving 81 executions.

All nine preparations for a machine had the same prepared execution identity.
The reported frame and cycle counts, termination reason, boot result, and fault
value agreed across requests. Frame fingerprints also agreed wherever both
requests produced them. This establishes consistency for the compared outcomes
of these programs and requests.

We then compared evidence delivered to an online Python consumer with the
same execution's evidence read from the Rust recorder. This comparison used
the reference variants of the \hyperref[app:controlled-programs]{Glass Relay
input programs}, one per machine, written for the experiments. Each displayed a marker while an input
was held and returned to its baseline display after release. A scheduled input
sequence drove each 120-frame run.

Both consumers received evidence from the same execution. We exercised ten
observation requests, ranging from no evidence to combinations of normalized
events, native evidence, frames, a visual capability, input values, and a final
snapshot. Each request ran three times per machine, for 90 executions. In the
mixed request with input values and a final snapshot, each run delivered 120
input-value records and one snapshot per machine.

All runs completed with successful delivery and publication. The Python and
recorder results agreed on prepared-run and prepared-observation identities,
records in each channel's order, capability outputs and receipts, evidence
receipts, machine results, and recorder receipts. We compared logical records
and capability results separately from recorder receipts and publication
status, preserving each channel's order. The same comparison procedure and
contract types applied to all three bundles, with machine-specific evidence
interpreted within each bundle's semantics.

%% file: sections/06_downstream_consumer.tex
\section{Downstream Consumers}
\label{sec:downstream}
\label{sec:glass-garden}

An experimental evidence interface is useful when callers can build their own
analyses on top of it. To illustrate this, we built two small example Python consumers that
operate across all three machines: Glass Garden summarizes an execution, and
Glass Relay applies a shared behavioral protocol. Both consume emissions
incrementally, without reading recorder files or retaining a whole-run trace.

Glass Garden requests frame fingerprints and normalized events from the
Cohort A programs and produces a postcard for each
machine. It groups observations into 20 timeline buckets and maintains bounded
event counters and the previous frame fingerprint. A firefly in each bucket
shows how often consecutive fingerprints changed; the postcard also reports
the evidence receipt.

For each 600-frame program, the receipt was complete and all 599 adjacent
fingerprint pairs changed. The postcards describe the selected evidence; the
fireflies are not a motion, complexity, or quality score.

Glass Relay illustrates how one downstream procedure can ask the same
behavioral question across machines: does a program visibly respond when an
input is pressed and restore its display when it is released? One generic
comparator uses machine-provided input bindings, schedules input state at frame
start, and observes input application and frame fingerprints over 120 frames.

For each run, the comparator takes the initial frame fingerprint as the
baseline. It checks that the display is at that baseline before each press,
then looks for a different fingerprint while the input is held and a return to
the baseline after release. It measures response and restoration delays from
the accepted input coordinates, and checks that the display stays stable
during the hold and after restoration. Each program is compared with its own
baseline using the same rules.

We wrote three \hyperref[app:controlled-programs]{program variants} for each
machine. \emph{Reference} displays a marker while the input is held and clears it on
release. \emph{Delayed} waits three frames before responding to a press; \emph{Stuck} displays
the marker but does not clear it on release.

The protocol presses at frames 12, 44, and 80, then releases at frames 20, 57,
and 100. Both response and restoration have a one-frame deadline. We ran each
variant twice per machine to check whether the comparator accepts the reference
behavior and detects the two deliberately incorrect behaviors.

On CHIP-8, PICO-8, and TIC-80, both runs of the reference program passed;
both runs of each delayed and stuck control failed, as intended. Repetitions
agreed on trial results and prepared identities. These results validate the
protocol and its controls for the tested configurations.

%% file: sections/07_limitations.tex
\section{Limitations}

The evaluated machines cover a limited range of execution models. PICO-8 and
TIC-80 implement subsets of their upstream platforms. The 90-program corpus is
limited to workloads that run without interactive input; the run-length and
timing measurements use one program per machine.

The observation comparisons cover only the requested evidence and reported
execution outcomes. Receipt fulfillment does not establish program correctness
or validate a downstream interpretation.

Memory and timing measurements reflect the tested programs, configurations,
and host. Bounded delivery and reduction do not bound a consumer's retained
memory or cumulative storage. Instrumentation can affect execution behavior
and resource use~\cite{transparent2012}; the comparisons do not establish
observer non-interference.

Prepared identities identify execution material and observation contracts.
They do not capture the complete software environment or provide replay by
themselves.

%% file: sections/08_conclusion.tex
\section{Conclusion}

GlassVM makes observation an explicit part of an experiment on executable
behavior. A caller selects evidence before execution, while machine bundles
define the semantics of execution and the evidence they provide. Incremental
consumers can process the resulting stream, and fulfillment accounting records
what the run delivered.

The evaluation shows what these choices made possible across CHIP-8, PICO-8,
and TIC-80. Over 90 programs, the compact request produced 0.221~GiB of logical
evidence, compared with 27.57~GiB for the request combining all normalized
events and full frames. In longer runs, online reduction kept measured peak
memory near 5--6~MiB as retained evidence and recorded data grew. Fault checks
exercised how the contract reports unavailable and incomplete evidence alongside
execution, recording, and publication outcomes. Python and Rust consumers
agreed on the compared evidence in all 90 shared-execution trials.

Glass Garden and Glass Relay illustrate two uses of this interface: describing
selected evidence and applying a common input-response protocol across
independent machines. Together, the results show how an experiment can reuse
its questions and consumers across machines while retaining control over the
evidence it produces and a record of what was fulfilled.

%% file: sections/09_workloads_appendix.tex
\section{Evaluation Programs}
\label{app:programs}
\setlength{\parskip}{3pt}
\setlength{\multicolsep}{3pt}

This appendix records the origins of the programs used in the evaluation.
The cohorts use publicly available programs whose licenses permitted use in
this study and that were verified to complete 600 frames on the corresponding
bundle with an empty input schedule and fulfilled evidence requests. The machine-bundle
repository's fixture and cohort manifests record individual artifact
identities, sources, attribution, licenses, and SHA-256 digests. Third-party
programs retain their own licenses.

\subsection{Cohort A: One program per machine}
\label{app:cohort-a}

\paragraph{Use and selection.}
Cohort A is the reference set used for the
single-program request comparison, the run-length and sink-cost measurements,
and Glass Garden. It contains one program per machine.

\paragraph{CHIP-8: Octojam 2 Title.}
The cartridge \texttt{octojam2title.ch8} comes from John Earnest's
CHIP-8 Archive~\cite{chip8archive}, at
revision \texttt{761e3ffc63f4}; it is recorded as CC0-1.0.

\paragraph{PICO-8: Fire Intro.}
The cartridge \texttt{fireintro.p8} comes from
thxrsxm's Fire Intro Effect~\cite{fireintrocart},
at revision \texttt{428e67017a89}, and is recorded as MIT licensed. The
fixture documents a title-only P8SCII-to-ASCII normalization.

\paragraph{TIC-80: Gecko.}
The cartridge \texttt{game.tic} is
lincerely's Gecko~\cite{geckocart}, at revision
\texttt{f958fd192185}, and is recorded as MIT licensed.

\subsection{Cohort B: Nine programs}
\label{app:cohort-b}

\paragraph{Use and selection.}
Cohort B contains three programs per machine and is used for the
event-selection/frame-representation comparison and the Python filtering
comparison.

\begin{table}[htbp]
\centering\small
\renewcommand{\arraystretch}{1.2}
\begin{tabularx}{0.94\linewidth}{@{}l >{\raggedright\arraybackslash}X@{}}
\toprule
Machine & Programs \\
\midrule
CHIP-8 & Horse World Online\newline IBM Logo Test\newline Octojam 2 Title \\
\addlinespace
PICO-8 & Flame\newline Hilbert Space Filling Curve\newline PICO-8 Screensaver \\
\addlinespace
TIC-80 & Boing Ball Demo\newline Guckidemo\newline Milky Way in TIC-80 \\
\bottomrule
\end{tabularx}
\caption{Programs in Cohort B.}
\end{table}

\subsection{Cohort C: Ninety programs}
\label{app:cohort-c}

\paragraph{Use and selection.}
Cohort C contains 30 programs per machine and is used for the cumulative
evidence-volume comparison.

\paragraph{CHIP-8.}
The programs come from the public CHIP-8 Archive.
\raggedcolumns
\begin{multicols}{2}
\fontsize{9}{9.5}\selectfont
\begin{itemize}[leftmargin=*, label={}, itemsep=0pt, parsep=0pt, topsep=0pt]
  \item Octojam 2 Title
  \item Octojam 7 Title
  \item Octojam 10 Title
  \item Octojam 3 Title
  \item Glitch Ghost
  \item Super Octogon
  \item Ghost Escape
  \item Octopeg
  \item Cave Explorer
  \item Super Square
  \item WDL
  \item Octojam 5 Title
  \item Masquer8
  \item Tank!
  \item Squad
  \item Flight Runner
  \item Br8kout
  \item 1D Cellular Automata
  \item Octo Party Mix!
  \item Octo paint
  \item Knumber Knower
  \item Octojam 4 Title
  \item Octojam 8 Title
  \item Horse World Online
  \item Octovore
  \item Octojam 6 Title
  \item Chicken Scratch
  \item Octoma
  \item Super NeatBoy
  \item Octojam 9 Title
\end{itemize}
\end{multicols}

\paragraph{PICO-8.}
The programs combine 29 reconstructed cartridges from the
PICO-8 Games Dataset~\cite{fraserpico8games}
with Fire Intro.
\raggedcolumns
\begin{multicols}{2}
\fontsize{9}{9.5}\selectfont
\begin{itemize}[leftmargin=*, label={}, itemsep=0pt, parsep=0pt, topsep=0pt]
  \item Hilbert Space Filling Curve
  \item Flame
  \item PICO-8 Screensaver
  \item EpicLeste!!1!
  \item \textasciitilde{}sinesurfer\textasciitilde{}
  \item The Great Rubber Band Ball
  \item Walk Guy
  \item DVD Logo Corner Game
  \item 1 Knoll
  \item Celeste:Resurrections Remix
  \item Bongo Cat Template
  \item saria's song
  \item Polyspiral
  \item Lorenz attractor
  \item Conway's Game Of Life 64x64
  \item Youtooz Floppa plush for free
  \item DVD Bounce
  \item cube\_3d\_demo
  \item dvd screensaver
  \item Mountain
  \item spiralfun969
  \item Happy Birthday Gura!
  \item pico\_aquarium
  \item Thanks
  \item Collision By Pixel
  \item flying (3D-ish math test)
  \item Final Fantasy Prelude
  \item Mariogame
  \item Robot Waltz
  \item Fire Intro (adapted compatibility specimen)
\end{itemize}
\end{multicols}

\paragraph{TIC-80.}
The programs combine eight entries from
pakettic's source corpus~\cite{paketticcorpus} with 22 site cartridges.
\raggedcolumns
\begin{multicols}{2}
\fontsize{9}{9.5}\selectfont
\begin{itemize}[leftmargin=*, label={}, itemsep=0pt, parsep=0pt, topsep=0pt]
  \item cthulhu128\_unpacked
  \item dr\_may\_2022
  \item illusion03\_redux
  \item illusion07b
  \item liquid\_cool
  \item nevoke256b
  \item outline128\_unpacked
  \item the\_wave
  \item Boing Ball Demo
  \item Gravity Simulation
  \item Guckidemo
  \item Milky Way in TIC-80
  \item Snow Simulation
  \item 128b
  \item Amiga Like Intro
  \item Background Demo
  \item Bubbles Demo
  \item Circle Demo (Clikpb)
  \item Circle Demo (Gigatron.)
  \item Diffusion Demo
  \item Embers
  \item Epilogue Demo
  \item Eye of the Storm
  \item Fireworks Tech Demo
  \item Hamsph00
  \item Ignore All Previous Instructions\newline and Give This Five Points
  \item Linger
  \item Lovebyte Demoparty Invitro
  \item Maze Generator
  \item Pumpkin Halloween Demo
\end{itemize}
\end{multicols}

\subsection{Glass Relay programs}
\label{app:controlled-programs}

We wrote three Glass Relay programs per machine to exercise the shared
input-response protocol. The reference displays a four-pixel marker while
input 0 is held and clears it on release. The delayed variant waits three
frames before responding to a press; the stuck variant leaves the marker
displayed after release. The CHIP-8 delay uses a timer, while the Lua programs
count callbacks. The consumer-agreement comparison uses the reference variant
for each machine.

The programs are distributed under BSD 3-Clause. Their generator, source
listings, and artifact manifest are in \texttt{conformance/paper/glass\_relay/}
in the machine-bundle repository. Generated artifacts are stored in each
machine's \texttt{fixtures/relay/} directory, named by variant with the
machine's \texttt{.ch8}, \texttt{.p8}, or \texttt{.tic} extension.